%% file: main.tex
\RequirePackage[T1]{fontenc}
\documentclass[conference,10pt,letterpaper]{IEEEtran}
\usepackage{cite}
\usepackage{amssymb}
\usepackage[cmex10]{amsmath}
\DeclareMathSizes{8}{8}{7}{7}
\DeclareFontShape{OMX}{cmex}{m}{n}{<->cmex10}{}
\usepackage{graphicx}
\usepackage{booktabs,array}
\usepackage{balance}
\usepackage[hidelinks]{hyperref}
\begin{document}
\flushbottom
\setlength{\abovedisplayskip}{4pt plus 1pt minus 1pt}
\setlength{\belowdisplayskip}{4pt plus 1pt minus 1pt}
\setlength{\abovedisplayshortskip}{2pt plus 1pt}
\setlength{\belowdisplayshortskip}{3pt plus 1pt minus 1pt}
\bstctlcite{fullauthors}
\title{Resource-Aware Satellite Federated Learning with Compressed Feature Delivery and Storage}
\author{
\IEEEauthorblockN{
Haoyu Wang$^{\dagger,\ddagger}$,
Yan Zhu$^{\dagger}$,
Xinfei Guo$^{\ddagger}$,
and Ting Wang$^{\dagger,*}$}
\IEEEauthorblockA{
$^{\dagger}$Software Engineering Institute,
East China Normal University, Shanghai 200062, China\\
$^{\ddagger}$Global College,
Shanghai Jiao Tong University, Shanghai 200240, China\\
$^{*}$Corresponding author: twang@sei.ecnu.edu.cn}
}
\maketitle
\AddToHookNext{shipout/foreground}{%
  \put(0,-\dimexpr\paperheight-28pt\relax){\makebox[\paperwidth][c]{%
    \parbox{\textwidth}{\centering\footnotesize This work has been submitted to the IEEE for possible publication. Copyright may be transferred without notice, after which this version may no longer be accessible.}}}%
}
\input{sections/body}
\renewcommand{\IEEEbibitemsep}{0pt plus 0.5pt}
\bibliographystyle{IEEEtran}
\bibliography{references}

\end{document}

%% file: sections/body.tex
\begin{abstract}
Space computing networks extend 6G intelligence through satellite--ground collaboration, enabling the development of large models for Earth observation. 
However, satellite-ground collaborative federated learning (FL) faces challenges from intermittent communication and limited on-board memory, which constrain both the delivery of training features and the storage of training samples on satellites. Therefore, we propose a resource-aware satellite federated learning framework that splits the trained model and combines ground-side frozen feature extraction with on-board lightweight head training. During the procedure, massive features are transmitted through satellite-ground links, which suffer from intermittent satellite-ground communication. Therefore, we design a source-channel multi-rate feature compression that preserves important information in compact feature payloads and reduces transmission pressure.  What's more, over-the-air computation (AirComp) is adopted to aggregate head updates through wireless superposition, with analysis of AirComp error and learning quality. 
What's more, we consider training sample storage and replay when satellites have lost contact with the ground stations to alleviate machine unlearning. To support training sample storage on resource-limited satellites, we propose
a mixed-precision feature storage schema according to sample importance. We conduct experiments on EuroSAT dataset, and in the 80-satellite experiment, the framework achieves 81.685\% average macro accuracy, exceeding the Q8 baseline by 2.746 percentage points. Ten matched four-client AirComp experiments reduce radio occupancy by 5.16\% on average while retaining 99.88\% of the digital baseline's average accuracy.
\end{abstract}

\section{Introduction}
Distributed intelligence is a central direction of 6G, with IMT-2030 identifying distributed training and computing support as network capabilities \cite{imt2030}. Space computing networks combine geographically distributed satellite observations with terrestrial computing capacity. Remote-sensing foundation models provide transferable representations for land-cover classification \cite{spectralgpt}, motivating learning architectures that exploit these complementary resources.

Federated learning (FL) trains a shared model through local updates and aggregation \cite{fedavg,fedprox}. Split FL further distributes model computation across clients and servers \cite{splitfed}. For satellite foundation-model training, Zhu et al. divide foundation models and aggregate parameters through ring-based intra-orbit aggregation and topology-aware satellite--ground and inter-orbit exchanges\cite{zhugc,zhu2025}. LEO-Split partitions training between satellites and the ground, using an auxiliary model during disconnected periods and pseudo-labeling to address limited labels and data imbalance \cite{leosplit}. For collaborative inference, SAI shares parameters across looped Transformer layers and formulates latency-aware execution as a shortest-path problem \cite{sai}. However, offloading backbone computation alone does not resolve the communication and storage demands of training: satellites must receive intermediate features over intermittent links and retain them for repeated local updates.

Therefore, we develop a resource-aware satellite FL framework with a ground-side frozen feature extraction module and on-board lightweight head training. Ground stations with the backbone network compute and return compressed features for training, and satellites update and transmit head parameters for aggregation. During the training, two resource challenges arise: short communication windows constrain feature delivery and parameter collection, while limited on-board storage constrains the training information storage.

Task-oriented feature delivery preserves prediction-relevant information \cite{taskib,shao2023}, while progressive transmission adapts feature delivery to classification requirements \cite{progressive}. These works consider the source or the channel state independently during feature delivery. With intermittent satellite-ground links, to transmit more important information, we provide multiple payload precisions through source-channel multi-rate feature compression based on task importance and channel state, and support over-the-air computation (AirComp) for wireless aggregation of head updates \cite{aircomp}. These mechanisms address complementary exchanges within one learning process.

Satellites store samples for replay. However, storage resources are tight on satellites, and fixed-precision storage ignores sample importance. We couple mixed-precision storage with format-conditioned residual adaptation: resident features are reused during disconnected periods, then decoded and adapted when sampled for training. Feature-wise linear modulation (FiLM) conditions intermediate representations through affine transformations \cite{film}. Our format-conditioned adaptive reconstruction instead applies bounded gating after activation to modulate the residual correction. Following the system-level perspective of Oort and FedScale \cite{oort,fedscale}, evaluation considers learning progress together with communication cost.

\begin{figure*}[!t]
\centering
\includegraphics[width=0.85\textwidth]{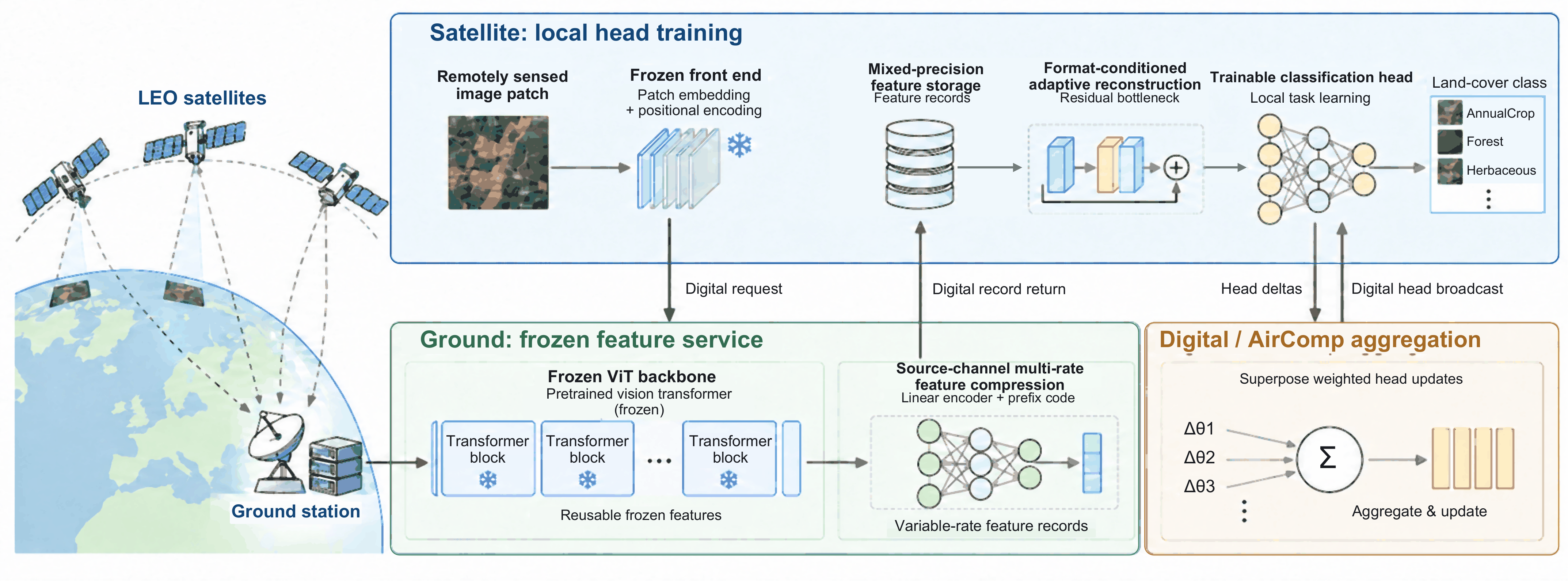}
\caption{Satellite--ground federated learning framework. Ground-side compression delivers features for on-board storage and reuse. Replayed features are decoded and adapted before local head training. Head updates are aggregated digitally or through optional AirComp, followed by digital model broadcast.}
\label{fig:architecture}
\end{figure*}

In this paper, we propose a distributed FL framework and tailor feature delivery and sample storage to alleviate resource shortage. The main contributions are as follows:
\begin{itemize}
\item \textbf{Resource-aware satellite--ground federated learning.} We integrate ground-side feature extraction, on-board head training, and update aggregation into a distributed framework for intermittent connectivity and limited satellite resources.
\item \textbf{Task-oriented communication.} We design source-channel multi-rate feature compression and optional AirComp to address feature delivery and head-update collection. For feature compression, we take both sample importance and channel conditions into account. For aggregation, we adopt AirComp to maximize channel utilization and analyze aggregation error to set AirComp parameters.
\item \textbf{Mixed-precision feature storage with adaptive learning.} We couple storage-aware precision selection with exemplar replay, supporting repeated head training from heterogeneous resident features with limited storage during disconnected periods.
\item \textbf{System-level and component-level evaluation.} We evaluate learning quality and communication cost in an 80-satellite system, examine the performance of feature compression and mixed-precision storage through ablation study, and quantify the resource savings of optional AirComp in matched four-client experiments.
\end{itemize}

The rest of the paper is organized as follows. Sections II and III present the communication and storage model and satellite FL framework. Section IV analyzes AirComp, Section V reports experiments, and Section VI concludes the paper.

\section{System Model}

Consider satellite set $\mathcal I$ and ground-station set $\mathcal S$ over horizon $[0,H]$. Orbital motion defines communication windows $\mathcal W_{ig}$ for satellite $i$ and station $g$, and $a_{ig}(t)=1$ indicates that their line-of-sight connection is available, and zero otherwise. Satellite $i$ holds labeled data $\mathcal D_i$. The frozen backbone $f_0$ produces $D$-dimensional features $x_j=f_0(z_j)$ from preprocessed observation $z_j$, with sample index $j$. Satellites train local heads $\theta_i$ on returned features; the ground aggregates updates into global head $\theta$ and broadcasts it.

\subsection {Satellite-ground communication model}

Feature delivery, head updates, and broadcasts share satellite-ground links. With bandwidth $B$ in hertz and linear received signal-to-noise ratio $\mathrm{SNR}(i,g,t)$, transmission over an additive white Gaussian noise channel gives the rate in bits per second:
\begin{equation}
r_i^g(t)=B\log_2\big(1+\mathrm{SNR}(i,g,t)\big).
\end{equation}
The maximum data volume, in bytes, that can be transmitted during communication window $w=[t_w^{\rm s},t_w^{\rm e}]\in\mathcal W_{ig}$ is
\begin{equation}
V_{igw}=\frac{1}{8}\int_{t_w^{\rm s}}^{t_w^{\rm e}}
a_{ig}(t)r_i^g(t)\,dt.
\label{eq:contactservice}
\end{equation}
Here $t_w^{\rm s}$ and $t_w^{\rm e}$ denote the window's start and end times, respectively. Transmitted bytes cannot exceed $V_{igw}$.

\subsection{Satellite storage model}
Satellite $i$ retains records $\mathcal C_i(t)$ for replay. Record $j$ occupies $s_j$ bytes for its encoded feature and metadata. With model and runtime footprint $M_{\rm assets}$, storage budget $M_i$ imposes
\begin{equation}
\sum_{j\in\mathcal C_i(t)}s_j+M_{\rm assets}\leq M_i,
\qquad i\in\mathcal I.
\label{eq:memory}
\end{equation}
Records are retained before decoding, enabling repeated updates during disconnected periods. Storage precision determines their footprint and fidelity.

\subsection{Federated learning objective}
Local head training minimizes classification loss on sampled features. For feature $\tilde x_j$ and label $y_j$, the minibatch loss is
\begin{equation}
\ell_{\mathcal S_i}(\theta_i)=\frac{1}{|\mathcal S_i|}
\sum_{j\in\mathcal S_i}\operatorname{CE}
 \big(h_{\theta_i}(\tilde x_j),y_j\big),
\label{eq:headloss}
\end{equation}
where $\mathcal S_i$ is a minibatch sampled from $\mathcal C_i(t)$, $h_{\theta_i}$ denotes the classification head, and $\operatorname{CE}$ is the cross-entropy loss. The backbone remains frozen, and the ground station aggregates delivered head updates to update $\theta$.

We assess learning progress through average macro accuracy:
\begin{equation}
Q_b^{\rm ref}=\frac{1}{H}\int_0^H
 A_{\rm ref}(\theta(t),b)\,dt.
\label{eq:q}
\end{equation}
Here $A_{\rm ref}(\theta(t),b)$ is the reference-set macro accuracy at time $t$ for feature payload $b$ in bytes, and $Q_b^{\rm ref}$ averages this accuracy over the evaluation horizon $H$.

\section{Satellite Federated Learning Framework and Resource Optimization}

The framework combines ground-side feature extraction with on-board head training. To reduce transmission pressure and preserve important information during distributed learning, a source-channel multi-rate feature compression and AirComp-based head aggregation schema is proposed. During disconnected periods, the framework trains models with sample replay to avoid forgetting. To store more important information, features are stored with mixed-precision and reused.

\subsection{Distributed deployment and federated learning}
Figure~\ref{fig:architecture} deploys the frozen backbone and feature compressor on the ground. Satellites retain a lightweight front end, feature storage, reconstruction and adaptation modules, and a trainable head. This placement offloads backbone computation to reduce on-board computation workload while protecting data privacy. Compression and adaptation are fitted offline, and online updates only train the head.

The training procedure is as follows. A satellite preprocesses an observation image and sends features to the ground. The ground station extracts and compresses feature representations, then sends them back. Local training samples from resident records or new observation images, decodes and adapts features, and updates the head. Finally, satellites return head updates for global aggregation and receive the new global head by broadcast.

\subsection{Task-oriented communication design}
Intermittent satellite-ground links transmit both features for local training and head updates for aggregation, which prolongs training time. Therefore, we design source-channel multi-rate feature compression to reduce transmitted feature payloads and adopt AirComp to share transmission resources across multiple head updates.

\subsubsection{Source-channel multi-rate feature compression}

For backbone features $x$, we normalize $\bar x=(x-\mu)/\sigma$ using offline feature-wise mean $\mu$ and standard deviation $\sigma$. The task-supervised linear encoder $E_\phi$ and decoder $D_\phi$, parameterized by $\phi$, preserve task-relevant source information under communication budget $b$, producing padded code $z_b$ and reconstructed feature $\hat x_b$:
\begin{equation}
\begin{aligned}
z_b&=\operatorname{pad}_{K}[\operatorname{FP16}(E_\phi(\bar x)_{1:k_b})],\\
\hat x_b&=\sigma\odot D_\phi(z_b)+\mu,\qquad k_b=b/2.
\end{aligned}
\label{eq:codec}
\end{equation}
Here $D=1024$, $\operatorname{pad}_K$ zero-pads to $K=512$, and $\odot$ denotes element-wise multiplication. Each 16-bit floating-point (FP16) coefficient occupies two bytes, so the payload budget $b$ retains $k_b=b/2$ coefficients. The payload budget is dynamically determined by instantaneous channel quality, available communication resource budgets, and link contact conditions, which are dominant constraints for intermittent space-ground links.

Over the payload budget set $\mathcal B$, the encoder and auxiliary classifier $h_\psi$ are jointly trained with a sample-importance-aware task loss, whose core objective is to preserve classification-relevant semantic information rather than raw feature fidelity. The training loss is:
\begin{equation}
\mathcal L_T=\mathbb E_{(x,y)}\left[ w(x,y)\cdot\frac{1}{|\mathcal B|}
 \sum_{b\in\mathcal B}\operatorname{CE}(h_\psi(\hat x_b),y)\right].
\label{eq:task}
\end{equation}

The expectation runs over offline feature--label pairs $(x,y)$. The auxiliary classifier provides task-driven supervision to enforce semantic preservation for classification. In contrast, an MSE comparator only optimizes point-wise reconstruction error and discards task semantics, while principal component analysis (PCA) delivers a fixed, task-agnostic linear projection without either sample importance awareness or channel-resource adaptation.

\subsubsection{Over-the-air head aggregation}
Ready satellites sharing a global-head version form group $G$. Satellite $i$ has $p$-parameter update $\Delta_i$ and aggregation weight $\alpha_i=m_i/\sum_{j\in G}m_j$, where $m_i$ is its local data weight. AirComp estimates $u_G=\sum_i\alpha_i\Delta_i$. For average per-symbol power limit $P_i$ and estimated complex gain $\hat h_i$, the root-mean-square amplitude $r_i$ and common scaling $a_G$ are
\begin{equation}
r_i=\|\Delta_i\|/\sqrt p,\qquad
 a_G=\min_{i:\alpha_i r_i>0}\frac{\sqrt{P_i}|\hat h_i|}{\alpha_i r_i}.
\end{equation}
The scaling respects all clients' power limits. Precoding gives $\bar s_i=a_G\alpha_i\Delta_i/\hat h_i$, with clipping coefficient $c_i=\min\{1,\sqrt{pP_i}/\|\bar s_i\|\}$.
The emitted vector is $s_i=c_i\bar s_i e^{-j\tilde\varphi_i}$, where $\tilde\varphi_i$ is the phase estimate recovered from the pilot message and $j=\sqrt{-1}$.

The receiver rescales the superposed signal to estimate $u_G$, updates the global head, and broadcasts it. Compression reduces feature payloads, while AirComp shares radio resources across head updates. Section~\ref{sec:aircomp} analyzes the resulting aggregation error and learning loss.

\subsection{Mixed-precision feature storage and adaptive learning}
Limited storage limits the number and fidelity of resident features. Mixed-precision storage controls their footprint, and read-time adaptation prepares the representations for head training.

\subsubsection{Capacity-aware mixed-precision feature storage}
The storage combines first-in, first-out (FIFO) handling with FP16/Q8 selection under capacity constraints. Feature records contain encoded features, labels, and format metadata, and satisfy Eq.~\eqref{eq:memory} and are stored before adaptive processing. When satellites and ground stations are disconnected, minibatches are formed by uniformly sampling records with replacement. The sampled payloads are decoded and fed into the residual adapter, which adaptively reconstructs features. This strategy decouples data acquisition and model training during disconnected periods.

\subsubsection{Format-conditioned adaptive reconstruction}

The adapter receives decoded feature $\hat x_b$ and descriptor $d_b$, which encodes payload, retained dimensionality, precision, and full-feature status. With normalized feature $v=(\hat x_b-\mu)/\sigma$, learned matrices $W_d,W_u$ project $v$ to an eight-dimensional bottleneck and back. Descriptor-dependent $\gamma,\beta$ control scaling and shifting. With $u=W_dv$, $d=d_b$, and Gaussian error linear unit (GELU), the reconstruction is defined as:
\begin{equation}
\begin{aligned}
R(\hat x_b,d_b)&=\hat x_b+\sigma\odot W_u[g(W_dv,d_b)],\\
g(u,d)&=\operatorname{GELU}(u)\odot2\operatorname{sigmoid}(\gamma(d))
+\beta(d).
\end{aligned}
\label{eq:r}
\end{equation}
A precision-specific residual correction is trained offline through short head-update sequences and frozen online. For Q8 uplink inputs, 128 B and 256 B share a low-rate branch, separate from the full-feature branch. FP16 uplink features remain unchanged.

Optimizer state persists across local updates. The ground aggregates completed groups sharing a global-head version and broadcasts the next version.

\section{AirComp Error and Learning Quality Analysis}
\label{sec:aircomp}

The aggregation scheme in Section~III introduces channel-dependent perturbations. We decompose the aggregation error into bias and noise to characterize the effect of transmit scaling, then relate this error to the learning loss. 
During a group transmission, true channel gain $h_i$ and phase offset $\varphi_i$ are constant. Independent circularly symmetric complex Gaussian noise $n_G\sim\mathcal{CN}(0,\sigma_n^2I_p)$ has variance $\sigma_n^2$ per complex coordinate, with identity matrix $I_p$. The real-valued aggregate is
\begin{equation}
\hat u_G=\frac{\operatorname{Re}(\sum_i h_i e^{j\varphi_i}s_i+n_G)}{a_G}
=u_G+b_G+\frac{\operatorname{Re}(n_G)}{a_G},
\end{equation}
where $b_G$ is the aggregation bias induced by channel mismatch, residual phase, and clipping:
\begin{equation}
b_G=\sum_i\alpha_i\left[\operatorname{Re}\!\left(
 c_i\frac{h_i}{\hat h_i}e^{j(\varphi_i-\tilde\varphi_i)}\right)-1\right]\Delta_i.
\end{equation}
Condition on $\mathcal F$, which fixes payloads, groups, data weights, channels, phase estimates, power limits, and admission decisions. Assuming additive white Gaussian payload noise independent of $\mathcal F$, substitution yields the exact identity
\begin{equation}
\mathrm E[\|\hat u_G-u_G\|^2/p\mid\mathcal F]
=\|b_G\|^2/p+\sigma_n^2/(2a_G^2).
\label{eq:mse}
\end{equation}
The factor $1/2$ follows from taking the real part of circular complex noise.

For matched digital model $\theta_D$, perturbation $e$ before 32-bit floating-point (FP32) conversion, and loss $\ell$ with $L$-Lipschitz gradient near $[\theta_D,\theta_D+e]$,
\begin{equation}
\ell(\theta_D+e)\leq\ell(\theta_D)+\nabla\ell(\theta_D)^Te
 +(L/2)\|e\|^2.
\label{eq:loss}
\end{equation}

The linear and quadratic terms in Eq.~\eqref{eq:loss} capture error--gradient alignment and error energy, respectively. For fixed updates and channel estimates without clipping, Eq.~\eqref{eq:mse} supports the largest feasible $a_G$ in Section~III by minimizing the noise contribution.

\section{Evaluation}
\input{sections/table1}
\input{sections/table2}
\begin{figure*}[!t]
\centering
\includegraphics[width=0.65\textwidth]{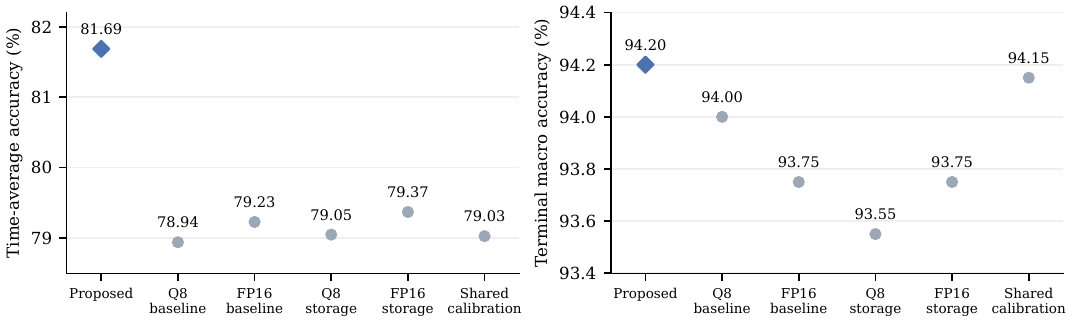}
\caption{Learning performance across six configurations in the 80-satellite digital evaluation (128 B, Q8 input). Left: average macro accuracy; right: final macro accuracy.}
\label{fig:system}
\end{figure*}
\subsection{Experimental setup}
\begin{enumerate}
   
\item {Training task and dataset.} Table~\ref{tab:settings} summarizes the task and resource configuration. We use EuroSAT \cite{eurosat} for ten-class land-cover classification with 1,024-dimensional features. The trainable two-layer classification head contains 49,690 parameters, while the ViT-L/16 backbone contains 303.30 million parameters and remains frozen. We allocate 4,050 examples to offline training of compression and adaptation modules, 540 to online head training, 270 to validation for model selection, and 540 to testing.
    \item {Constellation model.} The system uses 80 satellites in four orbital planes and six ground stations, with Systems Tool Kit (STK)-derived communication over 24 hours. The 540 online training examples are distributed across satellites. All experiments share the same data partitions and communication periods. The 16 MB storage budget covers persistent model files, feature records, and runtime allocations, including a 1 MiB workspace. FP16/Q8 denotes uplink feature precision; stored records contain compressed payloads and metadata.
    \item {Baselines. }Uplink feature precision and compressed payload size are distinct settings. The Q8 and FP16 baselines retain source-channel multi-rate feature compression and the shared adapter while fixing uplink precision. The Q8 storage and FP16 storage variants additionally retain the proposed precision-specific correction.
    \item {Metrics. }We measure average macro accuracy using Eq.~\eqref{eq:q}, integrating accuracy at 48-minute intervals. Final macro accuracy, minimum class recall, and negative log-likelihood (NLL) characterize final classification performance, the weakest performance, and predicted-label probabilities. Accuracy is reported in percent and NLL in natural-log units. Total traffic, in GB, includes deployment, feature transmission, head updates, and broadcasts. Each configuration uses the same communication periods.
\end{enumerate}

\subsection{Learning progress and final quality}
Under the same communication and storage conditions, the proposed method reaches 81.685\% average and 94.200\% final macro accuracy, improving on the Q8 baseline by 2.746 and 0.200 percentage points, as shown in Fig.~\ref{fig:system}. The larger average gain reflects improved learning progress. Table~\ref{tab:components} also reports the lowest NLL, 0.1889, and an 85.0\% minimum recall tied with the Q8 baseline.

The Q8 storage and FP16 storage variants retain correction while fixing uplink precision. Shared calibration retains adaptive precision selection but uses identical correction weights for the low-rate and full-feature branches. The complete design achieves higher average and final accuracy than these variants. Under fixed precision, adding correction slightly improves average accuracy, whereas final accuracy decreases for Q8 and remains unchanged for FP16.

\subsection{Communication cost}
\begin{figure}[!t]
\centering
\includegraphics[width=0.66\columnwidth]{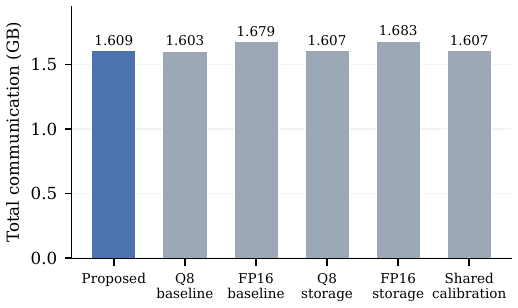}
\caption{Total traffic under the 24-hour simulation.}
\label{fig:controls80}
\end{figure}
Figure~\ref{fig:controls80} reports 1.608730 GB for the proposed framework, which is 0.35\% more than the Q8 baseline and 4.17\% less than the FP16 baseline. Q8 reduces all record sizes through quantization, including important samples, while FP16 retains greater numerical precision for unimportant samples. The proposed storage schema selects optimal formats under capacity constraints to store more important samples, while adaptation prepares decoded features for learning. This yields higher accuracy with traffic close to Q8.

Q8 storage gives 79.048\% average accuracy at 1.607052 GB, and Shared calibration gives 79.026\% at 1.607457 GB. The proposed design reaches 81.685\% at a similar communication cost. All experiments use compression and replay. Traffic counts deployment, feature transmission, control information, and head exchange, so it reflects completed system exchanges beyond feature payloads.

\subsection{Compression and adaptation mechanisms}
\input{sections/table3_components}
At equal payloads, source-channel multi-rate feature compression reaches 94.483/95.283\% macro accuracy at 128/256 B, exceeding the strongest PCA/MSE configuration by 2.316/3.650 percentage points as shown in Table~\ref{tab:offline_components}. PCA retains high-variance directions, while MSE minimizes feature reconstruction error. Neither objective directly prioritizes class discrimination. The task loss in Eq.~\eqref{eq:task} trains the transmitted features to preserve label-relevant information. Even without conditioning, it exceeds PCA/MSE baselines.

The FiLM comparator uses $\operatorname{GELU}((1+\gamma)\odot W_dv+\beta)$. Both adapters have 16,528 parameters versus 16,384 for the unconditional adapter, excluding additional system correction. Across PCA, MSE, and source-channel compression at 128/256/512/1024 B (12 configurations), mean accuracy is 93.703\% versus 93.167\% for FiLM, a 0.536-point gain.

Both use the same residual path and format descriptors, including precision information. FiLM applies affine modulation before GELU, whereas our adapter scales activated bottleneck features with a bounded gate and then adds a shift. This structure provides format-dependent control over the residual correction while preserving the decoded feature through the skip connection.

\subsection{AirComp resource efficiency}
\begin{figure}[!t]
\centering
\includegraphics[width=0.66\columnwidth]{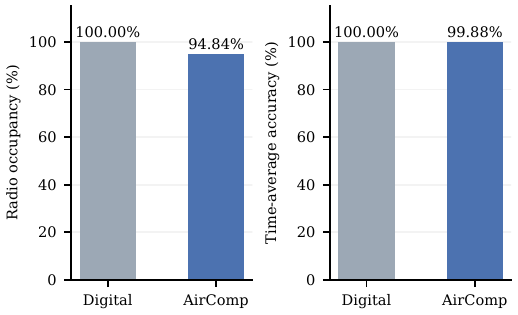}
\caption{AirComp versus digital aggregation over ten matched four-client runs at 128 B. Left: radio occupancy; right: time-average accuracy. Both are expressed relative to the matched digital reference (100\%).}
\label{fig:aircomp4}
\end{figure}
The aggregation experiment compares digital aggregation and AirComp delivery for task-head updates from four clients to one receiver. We use $h_i=\hat h_i=1$, power limit $P_i=1$, noise variance $\sigma_n^2=0.001$, residual phase 0.1 rad, and zero residual frequency and timing offsets. With inactive clipping and uncompensated phase, $\hat u_G=\cos(0.1)u_G+\operatorname{Re}(n_G)/a_G$.
This setting connects the implemented aggregation to the bias--noise decomposition in Eq.~\eqref{eq:mse}.

Across all ten matched runs, AirComp reduces radio occupancy, averaging 94.84\% of digital transmission while retaining 99.88\% of its average accuracy at 128 B, as in Fig.~\ref{fig:aircomp4}. The average accuracy decrease is 0.091 percentage points. Wireless superposition reduces radio occupancy; residual phase attenuates the aggregate by $\cos(0.1)$, and additive noise perturbs it, as described in Eq.~\eqref{eq:mse}.

\balance
\section{Conclusion}
We presented a resource-aware satellite federated learning framework combining ground-side feature extraction and on-board head training. For transmission and storage optimization during training, we design source-channel multi-rate feature compression, mixed-precision storage, and format-conditioned adaptation to transmit and store important samples, which are beneficial to training results. The 80-satellite experiments demonstrate improved learning progress and quality. Matched four-client experiments show that AirComp reduces radio occupancy while closely preserving learning quality. The framework integrates these mechanisms to train foundation models with intermittent satellite-ground connectivity and limited satellite resources.

%% file: sections/table1.tex
\begin{table}[!t]
\caption{Experimental task, data partition, and resource settings.}
\label{tab:settings}
\centering\footnotesize
\begin{tabular}{@{}p{.29\columnwidth}p{.66\columnwidth}@{}}
\toprule
Item & Setting \\
\midrule
Task / features & EuroSAT, 10 land-cover classes; 1,024-dimensional frozen features \\
Offline training & 4,050 examples for compression and adaptation modules \\
Online train / val. / test & 540 / 270 / 540 examples \\
Trainable model & Two-layer classification head: 49,690 parameters \\
Satellite system & 80 satellites, four orbital planes, six ground stations; 24 h \\
Storage / runtime & 16 MB combined budget for model files, records, and runtime \\
AirComp experiment & Four clients, one receiver; ten matched runs \\
\bottomrule
\end{tabular}
\end{table}

%% file: sections/table2.tex
\begin{table*}[!t]
\centering
\caption{Learning quality and total communication in the selected 80-satellite run (128 B, Q8 input). Bold indicates the best value in each column.}
\label{tab:components}
\small
\setlength{\tabcolsep}{5pt}
\begin{tabular}{lrrrrr}
\toprule
Method & Time-average (\%) $\uparrow$ & Terminal macro (\%) $\uparrow$ & Minimum recall (\%) $\uparrow$ & NLL $\downarrow$ & Traffic (GB) $\downarrow$\\
\midrule
Proposed & \textbf{81.685} & \textbf{94.200} & \textbf{85.0} & \textbf{0.1889} & 1.608730\\
Q8 baseline & 78.939 & 94.000 & \textbf{85.0} & 0.1957 & \textbf{1.603145}\\
FP16 baseline & 79.228 & 93.750 & 82.5 & 0.1942 & 1.678685\\
Q8 storage & 79.048 & 93.550 & 82.5 & 0.1978 & 1.607052\\
FP16 storage & 79.369 & 93.750 & 82.5 & 0.1947 & 1.682640\\
Shared calibration & 79.026 & 94.150 & 82.5 & 0.1937 & 1.607457\\
\bottomrule
\end{tabular}
\end{table*}

%% file: sections/table3_components.tex
\begin{table}[!t]
\centering
\caption{Offline evaluation of source-channel multi-rate feature compression and format-conditioned residual adaptation.}
\label{tab:offline_components}
\small
\setlength{\tabcolsep}{7pt}
\begin{tabular}{@{}lrr@{}}
\toprule
\multicolumn{3}{@{}l}{\textbf{Compression: macro accuracy (\%)}}\\
Compression / adapter & 128 B & 256 B\\
\midrule
Source-channel / unconditional & \textbf{94.483} & \textbf{95.283}\\
PCA / unconditional & 90.417 & 90.133\\
PCA / FiLM & 90.500 & 90.467\\
PCA / conditioned & 91.283 & 91.117\\
MSE / unconditional & 90.967 & 91.633\\
MSE / FiLM & 92.167 & 91.400\\
MSE / conditioned & 91.567 & 91.200\\
\midrule
\multicolumn{3}{@{}l}{\textbf{Adaptation: mean over 12 configurations (\%)}}\\
Residual adapter & \multicolumn{2}{c}{\textbf{93.703}}\\
Parameter-matched FiLM & \multicolumn{2}{c}{93.167}\\
\bottomrule
\end{tabular}
\end{table}